\documentclass[11pt,letterpaper]{article}
\ifdefined\pdftrailerid\pdftrailerid{}\fi
\usepackage[T1]{fontenc}
\usepackage{lmodern}
\usepackage[margin=1.05in,headheight=15pt,headsep=16pt]{geometry}
\usepackage{amsmath,amssymb,amsthm,booktabs,array}
\usepackage{authblk}
\usepackage{xcolor}
\definecolor{ink}{RGB}{24,66,96}
\usepackage[colorlinks=true,linkcolor=ink,citecolor=ink,urlcolor=ink,
 bookmarksnumbered=true,pdfdisplaydoctitle=true,
 pdftitle={Refuting the Strong SetIntersection Conjecture by a Polynomial Factor}]{hyperref}
\newtheorem{theorem}{Theorem}
\newtheorem{proposition}{Proposition}
\newtheorem{corollary}{Corollary}
\newtheorem{lemma}{Lemma}
\newcommand{\ceil}[1]{\left\lceil #1\right\rceil}
\newcommand{\ind}{\mathbf 1}

\allowdisplaybreaks[1]
\title{\vspace{-2.3em}\bfseries Refuting the Strong SetIntersection\\
  Conjecture}

\author[1,2,*]{Brandon Smith}

\affil[1]{Science Systems and Applications, Inc., Lanham, MD 20706, USA}
\affil[2]{NASA Goddard Space Flight Center, Greenbelt, MD 20771, USA}
\affil[*]{Correspondence: \href{mailto:b.smith@nasa.gov}{b.smith@nasa.gov}}
\date{}
\definecolor{active}{RGB}{0,98,104}
\definecolor{dormant}{RGB}{88,100,110}
\definecolor{grid}{RGB}{190,201,209}
\definecolor{rowshade}{RGB}{231,237,242}
\definecolor{hitshade}{RGB}{213,236,233}
\definecolor{ruleink}{RGB}{109,127,140}
\newcommand{\atpoint}[3]{\put(#1,#2){\makebox(0,0){#3}}}
\newcommand{\vertex}[4]{%
  \put(#1,#2){\color{#4}\linethickness{.8pt}\circle{22}}%
  \atpoint{#1}{#2}{\color{#4}\small$#3$}}
\newcommand{\strongsum}[1]{{\color{active}\mathbf{#1}}}

\newcommand{\forestfigure}{%
 \begingroup\setlength{\unitlength}{1pt}%
 \begin{picture}(456,133)
  \atpoint{96}{124}{\small\textit{Cells and edge labels}}
  \atpoint{337}{124}{\small\textit{Sums in the four active cells}}
  \put(205,4){\color{grid}\rule{.5pt}{104pt}}
  {\color{active}\linethickness{1.05pt}
   \put(27,60){\line(1,0){30}}
   \put(81,60){\line(1,0){30}}
   \put(135,60){\line(1,0){30}}
   \atpoint{42}{47}{$10$}\atpoint{96}{47}{$11$}\atpoint{150}{47}{$12$}}%
  {\color{dormant}\linethickness{.65pt}
   \qbezier[45](22,70)(69,116)(116,70)
   \atpoint{69}{103}{$13$}
   \multiput(81,15)(4,0){8}{\line(1,0){2}}
   \atpoint{96}{26}{$14$}}%
  \vertex{15}{60}{1}{active}\vertex{69}{60}{0}{active}
  \vertex{123}{60}{2}{active}\vertex{177}{60}{3}{active}
  \vertex{69}{15}{4}{dormant}\vertex{123}{15}{5}{dormant}
  \put(335,55){\makebox(0,0){%
    \small\renewcommand{\arraystretch}{1.2}\setlength{\tabcolsep}{9pt}%
    \begin{tabular}{@{}lrrrr@{}}
     \toprule
     & $s_0$ & $s_1$ & $s_2$ & $s_3$\\
     \midrule
     Initially & $21$ & $\strongsum{10}$ & $23$ & $12$\\
     After $x_1$ & $\strongsum{11}$ & $0$ & $23$ & $12$\\
     After $x_2$ & $0$ & $0$ & $\strongsum{12}$ & $12$\\
     After $x_3$ & $0$ & $0$ & $0$ & $0$\\
     \bottomrule
    \end{tabular}}}
 \end{picture}%
 \endgroup}

\newcommand{\matrixrow}[5]{%
  \atpoint{10.5}{#1}{#2}\atpoint{31.5}{#1}{#3}%
  \atpoint{52.5}{#1}{#4}\atpoint{73.5}{#1}{#5}}
\newcommand{\matrixgrid}[1]{%
  \put(0,63){\color{#1}\rule{84pt}{21pt}}%
  {\color{grid}\linethickness{.45pt}%
   \multiput(0,0)(21,0){5}{\line(0,1){84}}%
   \multiput(0,0)(0,21){5}{\line(1,0){84}}}%
  {\color{ruleink}\linethickness{.6pt}\put(0,0){\framebox(84,84){}}}}
\newcommand{\windowfigure}{%
 \begingroup\setlength{\unitlength}{1pt}\small
 \begin{picture}(456,143)
  \atpoint{65}{134}{Shared array $A$}
  \atpoint{194}{134}{Window $A[I,J]$}
  \atpoint{302}{134}{Correction $FG$}
  \atpoint{410}{134}{Edge sums}
  \put(17,6){\begin{picture}(104,104)
    {\color{rowshade}
     \multiput(0,97.5)(0,-26){4}{\rule{104pt}{6.5pt}}
     \multiput(6.5,0)(26,0){4}{\rule{6.5pt}{104pt}}}%
    {\color{grid}\linethickness{.35pt}
     \multiput(0,0)(6.5,0){17}{\line(0,1){104}}
     \multiput(0,0)(0,6.5){17}{\line(1,0){104}}}%
    {\color{ink}
     \multiput(6.5,97.5)(26,0){4}{\rule{6.5pt}{6.5pt}}
     \multiput(6.5,71.5)(26,0){4}{\rule{6.5pt}{6.5pt}}
     \multiput(6.5,45.5)(26,0){4}{\rule{6.5pt}{6.5pt}}
     \multiput(6.5,19.5)(26,0){4}{\rule{6.5pt}{6.5pt}}}%
    {\color{ruleink}\linethickness{.6pt}\put(0,0){\framebox(104,104){}}}%
    \footnotesize
    \atpoint{-9}{100.75}{0}\atpoint{-9}{74.75}{4}
    \atpoint{-9}{48.75}{8}\atpoint{-9}{22.75}{12}
    \atpoint{9.75}{112}{1}\atpoint{35.75}{112}{5}
    \atpoint{61.75}{112}{9}\atpoint{87.75}{112}{13}
  \end{picture}}
  \put(128,58){\color{ink}\vector(1,0){17}}
  \put(152,16){\begin{picture}(84,84)
   \matrixgrid{rowshade}%
   \matrixrow{73.5}{55}{26}{57}{30}
   \matrixrow{52.5}{16}{16}{16}{0}
   \matrixrow{31.5}{34}{16}{34}{18}
   \matrixrow{10.5}{18}{0}{18}{18}
  \end{picture}}
  \atpoint{248}{58}{\large$-$}
  \put(260,16){\begin{picture}(84,84)
   \matrixgrid{rowshade}%
   \matrixrow{73.5}{34}{16}{34}{18}
   \matrixrow{52.5}{16}{16}{16}{0}
   \matrixrow{31.5}{34}{16}{34}{18}
   \matrixrow{10.5}{18}{0}{18}{18}
  \end{picture}}
  \atpoint{356}{58}{\large$=$}
  \put(368,16){\begin{picture}(84,84)
   \matrixgrid{hitshade}%
   {\color{active}\bfseries\matrixrow{73.5}{21}{10}{23}{12}}%
   \matrixrow{52.5}{0}{0}{0}{0}
   \matrixrow{31.5}{0}{0}{0}{0}
   \matrixrow{10.5}{0}{0}{0}{0}
  \end{picture}}
 \end{picture}%
 \endgroup}

\newcommand{\bitline}[4]{%
 \put(0,#1){\begin{picture}(456,20)
 \atpoint{29}{10}{Layer $#2$}%
 \multiput(64,0)(21,0){13}{\color{grid}\framebox(21,20){\color{dormant}\textsf{L}}}%
 \put(#3,0){\color{hitshade}\rule{21pt}{20pt}}%
 \put(#3,0){\linethickness{.85pt}\color{active}\framebox(21,20){\textsf{\textbf{C}}}}%
 \put(351,10){\makebox(0,0)[l]{#4}}%
 \end{picture}}}
\newcounter{addrpos}
\newcommand{\addressfigure}{%
 \begingroup\setlength{\unitlength}{1pt}\small
 \begin{picture}(456,98)
  \atpoint{29}{90}{Position}
  \setcounter{addrpos}{1}%
  \multiput(74.5,90)(21,0){13}{\makebox(0,0){\footnotesize\arabic{addrpos}}\stepcounter{addrpos}}%
  \bitline{64}{s}{127}{queried window}
  \bitline{35}{t}{232}{coordinate bit fixed}
  \bitline{6}{t'}{127}{coordinate bit varies}
 \end{picture}%
 \endgroup}

\def\spacepath{0 94 m 24.0404 79.7576 l 170 0 l }
\def\savingpath{0 0 m 29.6970 75.7576 l 210 0 l }
\newcommand{\tradeofffigure}{%
 \begingroup\setlength{\unitlength}{1bp}\footnotesize
 \begin{picture}(456,145)
  \atpoint{108}{138}{\small\textit{Space exponent $s$}}
  \atpoint{347}{138}{\small\textit{Saving exponent $\varepsilon=2-\tau-s$}}
  \put(25,29){\begin{picture}(170,94)
   \pdfliteral{q
     .76 .80 .83 RG .38 w 0 47 m 170 47 l 0 94 m 170 94 l S
     .34 .39 .43 RG .55 w 0 94 m 0 0 l 170 0 l S
     0 0 m 0 -3 l 24.0404 0 m 24.0404 -3 l 85 0 m 85 -3 l
     127.5 0 m 127.5 -3 l 170 0 m 170 -3 l S
     0 .384 .408 RG 1.15 w 1 j \spacepath S
     .094 .259 .376 RG .85 w [4 3] 0 d 0 94 m 170 0 l S
     [] 0 d .5 w 88 48 m 101 62 l S
     0 .384 .408 RG 24.04 77 m 24.04 62 l S Q}%
   \atpoint{-12}{94}{$2.0$}\atpoint{-12}{47}{$1.5$}\atpoint{-12}{0}{$1.0$}
   \atpoint{0}{-10}{$0$}\atpoint{24.0404}{-10}{$14/99$}
   \atpoint{85}{-10}{$1/2$}\atpoint{127.5}{-10}{$3/4$}\atpoint{170}{-10}{$1$}
   \atpoint{114}{69}{\color{ink}Conjecture: $2-\tau$}
   \atpoint{24}{55}{\color{active}This index}
   \put(24.0404,79.7576){\color{white}\circle*{7}}
   \put(24.0404,79.7576){\color{active}\circle*{5}}
   \atpoint{85}{-24}{Search overhead exponent $\tau$}
  \end{picture}}
  \put(241,29){\begin{picture}(210,94)
   \pdfliteral{q
     .835 .925 .914 rg \savingpath h f
     .76 .80 .83 RG .38 w 0 44.1176 m 105 44.1176 l 0 75.7576 m 29.6970 75.7576 l S
     .34 .39 .43 RG .55 w 0 94 m 0 0 l S
     0 0 m 0 -3 l 29.6970 0 m 29.6970 -3 l 105 0 m 105 -3 l
     157.5 0 m 157.5 -3 l 210 0 m 210 -3 l S
     0 .384 .408 RG .55 w [1.5 1.5] 0 d
     29.6970 0 m 29.6970 75.7576 l 105 0 m 105 44.1176 l S
     [] 0 d 1.15 w 1 j \savingpath S
     .094 .259 .376 RG .85 w [4 3] 0 d 0 0 m 210 0 l S Q}%
   \atpoint{-16}{75.7576}{$1/99$}\atpoint{-16}{44.1176}{$1/170$}
   \atpoint{-7}{0}{$0$}
   \atpoint{0}{-10}{$0$}\atpoint{29.6970}{-10}{$14/99$}
   \atpoint{105}{-10}{$1/2$}\atpoint{157.5}{-10}{$3/4$}\atpoint{210}{-10}{$1$}
   \put(29.6970,75.7576){\color{white}\circle*{7}}
   \put(29.6970,75.7576){\color{active}\circle*{5}}
   \atpoint{42}{88}{\color{active}Theorem~\ref{thm:main}}
   \atpoint{121}{55}{\color{active}$(1-\tau)/85$}
   \atpoint{56}{27}{\color{active}$\tau/14$}
   \put(13,31){\color{active}\linethickness{.45pt}\line(5,-1){28}}
   \atpoint{105}{-24}{Search overhead exponent $\tau$}
  \end{picture}}
 \end{picture}%
 \endgroup}

\begin{document}
\maketitle
\vspace{-3.1em}
\begin{abstract}
We refute the Strong SetIntersection Conjecture, which asserts that any data structure supporting intersection reporting in time \(O(T+p)\) requires \(\widetilde{\Omega}(N^2/T)\) space, where \(N\) is the total size of the input sets and \(p\) is the size of the reported intersection. For every fixed \(0<\tau<1\) and \(T=\lceil N^\tau\rceil\), we give a deterministic data structure on the word RAM with worst-case query time \(O(T+p)\) and space \(O(N^{2-\varepsilon}/T)\) words, where \(\varepsilon=\min\{\tau/14,(1-\tau)/85\}\). The data structure can be constructed deterministically in $O(N^2)$ time within the stated space bound. This yields a polynomial improvement over the conjectured space bound throughout the entire range of polynomial search overheads, with a saving of \(N^{1/99}\) at \(\tau=14/99\). This result also establishes a polynomial separation between the word RAM and the pointer machine for static SetIntersection reporting.

The central idea is to encode the intersections of many pairs of sets in a shared array. We arrange the entries so that a query can isolate the contribution of a particular pair by subtracting a sum of outer products, evaluated efficiently using exact rectangular matrix multiplication. The resulting entries are sums of edge labels at the vertices of a forest, from which the common elements are recovered by successive leaf deletions. We provide\footnote{https://github.com/BrandonSmithJ/SSI-disproof} a Lean 4 formalization of the combinatorial construction, reporting correctness, and asymptotic bounds in an explicit array and loop cost model, incorporating an existing formalization of the required matrix multiplication theorem.
\end{abstract}
\begin{quotation}\small
\noindent\textbf{Author's note.}
Generative AI contributed to the development of the ideas, arguments, formalization, and writing of this manuscript. The principal mathematical results have been formalized in Lean 4, subject to the scope and limitations described in Section 1.3. The manuscript has not yet undergone an independent review of the complete argument.
\end{quotation}

\section{Introduction}

Consider an inverted index that lists the documents containing each
term in a collection. Two common terms may occur together in very
few documents, in which case scanning either list can take much
longer than writing the answer. Storing the answer for every pair
has the opposite drawback: a document containing $s$ distinct terms
appears on $\binom{s}{2}$ such lists. How much information can different
pairs share without increasing the time needed to report the answer?
Let $S_1,\ldots,S_m$ be a fixed family of $m$ sets of total size
$N=\sum_{i=1}^m |S_i|$. A query specifies $i,j$ and asks for each
of the $p=|S_i\cap S_j|$ common elements once. We seek a worst-case
time bound of $O(T+p)$, where the search overhead $T$ is fixed
before the query pair is known. If $S$ denotes space in words,
the standard tradeoff gives $ST=O(N^2)$.
\pagebreak

\begin{figure}[!ht]
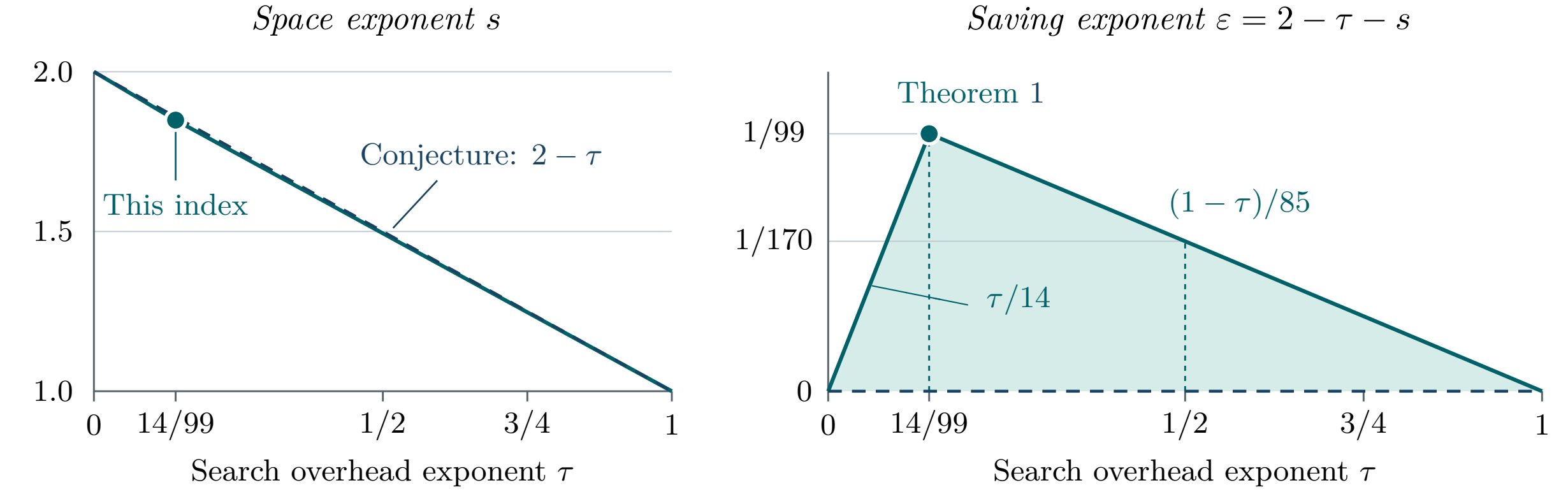

\centering
\tradeofffigure
\caption{Space $S=O(N^s)$ for reporting in time $O(N^\tau+p)$.
The left panel compares the conjectured exponent $2-\tau$ (dashed)
with our bound (solid). The right panel shows the saving $\varepsilon$.
The dots mark Theorem~\ref{thm:main}, proved in the main text:
at $\tau=14/99$, a single shared array reduces the space exponent
from $184/99$ to $183/99$. Corollary~\ref{cor:range} in
Appendix~\ref{app:range} gives the full curve for fixed $0<\tau<1$,
using a partition by element when $\tau>14/99$. The endpoints are limits.}
\label{fig:tradeoff}
\end{figure}

The standard index~\cite[Appendix~C.1]{GLP} scans the smaller set
if it has at most $T$ elements, testing each for membership in the
other set in constant time. Otherwise it returns a stored answer.
There are at most $N/T$ sets of size greater than $T$, and for each
such set $S_i$,
\begin{equation}\label{eq:charge}
                  \sum_{j=1}^m |S_i\cap S_j|\le \sum_{j=1}^m |S_j|=N .
\end{equation}

Thus $O(N^2/T)$ words suffice for the stored answers.

Goldstein, Kopelowitz, Lewenstein, and Porat~\cite[Problem~2 and
Conjecture~4]{GKLP} conjectured that every index with this query
time requires $\widetilde\Omega(N^2/T)$ space, where the tilde
suppresses polylogarithmic factors~\cite[p.~1, footnote~1]{GKLP}.
We show that even the weaker requirement $ST\ge N^{2-o(1)}$ fails.

\begin{theorem}[using Theorem~\ref{thm:thin} below]\label{thm:main}
On a word RAM with $\Theta(\log N)$-bit words, any family of sets
of total size $N\ge2$ admits a static index reporting the $p$ common
elements of any two sets in worst-case time $O(N^{14/99}+p)$.
Construction takes deterministic $O(N^2)$
time. The space, including construction and query workspace, is
$O(N^{183/99})$ words.
\end{theorem}

At $T=\Theta(N^{14/99})$ the standard bound is $O(N^{184/99})$ words.
Theorem~\ref{thm:main} gives $ST=O(N^{197/99})$, refuting the conjecture.
The saving is polynomial for every fixed $0<\tau<1$ at $T=\ceil{N^\tau}$
with the extension in Appendix~\ref{app:range} (Figure~\ref{fig:tradeoff}).

\subsection{How queries share information}

It is useful to count the cost of storing the answers in two ways.
Equation~\eqref{eq:charge} fixes one of the sets and sums over the
other. Suppose instead that we fix a document. If it contains $f$
terms, it contributes the same document identifier to a square of
$f^2$ ordered pairs of terms, including equal terms. We can afford
to store these copies for documents containing few terms. For the
remaining documents, we would like to retain the simple description
of this square without having to examine each document at query time.

Imagine encoding each answer in a square of integers. We give each
document two cells and, if it contains both terms, add the same
number at both cells. Regard the cells as vertices and the documents
as edges. If the edges for the common documents form a forest, we
can read the number at a leaf, report one document and undo its two
additions. A cycle in the graph of all documents need not cause a
problem, since a query may use only some of its edges.

Storing a separate square for every answer would defeat our purpose.
Instead we arrange the squares in several arrays of the same dimensions,
called \emph{layers}, and store only their entrywise sum. Each layer
has a group of lists along each axis. The square for two lists lies
at the crossing of their rows and columns. We permute the rows and
columns differently in different layers. Thus the rows of one list
in the first layer might be the first rows of many lists in the second.

Suppose the same holds for the columns. When we read a whole square
of the first layer from the sum, we see just the upper left cell of
each of many squares of the second layer. A document using that
cell contributes at \emph{every} crossing of two lists containing it,
even if we plan to answer the corresponding query from another
layer. Hence one column vector and one row vector describe all
these additions. If the query sees only a few distinct cell
positions in each other layer, we can store a short description
of what to subtract. Figure~\ref{fig:window} gives an example.

The two choices in the construction answer different questions.
The choice of edges determines which queries can use a layer and
how many documents can contribute at any one cell. The choice of
addresses determines how many cells of one layer a query on
another can see. We make both choices by averaging, obtaining a
bound for every query.

\subsection{Related work and model of computation}

Cohen and Porat~\cite[Theorems~1 and~2 of the preprint]{CP} give
a linear-space index with a $\sqrt{Np}$ term in the reporting time.
Our interest is in bounds in which each additional output costs
only a constant in the total query time. Kopelowitz and
Vassilevska Williams~\cite[Sections~1 and~2.1]{KVW} study the
tradeoff between preprocessing time and query time. The conjecture
we address concerns the space retained by the index and places no
upper bound on the preprocessing time.

There is also a distinction between reporting and deciding whether
the intersection is empty. For the latter problem the Strong
SetDisjointness Conjecture~\cite[Conjecture~3]{GKLP} has denominator
$T^2$ rather than $T$. Tomar~\cite[Corollary~4.2]{Tomar} refutes
that conjecture for a range of small polynomial query times. An
emptiness test alone does not give a way to report all $p$ elements
in $O(T+p)$ time.

Afshani and Nielsen~\cite[Table~1 and Theorem~9; Corollary~16 of
the full version]{AN} proved that a pointer machine reporting the
intersection in $O(T+p)$ time requires space satisfying
$ST=\Omega(N^{2-o(1)})$. In their model a query starts at a root
and visits a connected set of memory cells containing the elements
it reports. On a word RAM we can compute an address from two set
identifiers and use the value at that address to compute another.
The distinction matters even when we charge $\Theta(\log N)$ bits
per word.

Goodrich and Mitzenmacher~\cite[p.~9 of the full version]{GM}
list the contents of an invertible Bloom lookup table by repeatedly
finding a cell with a single remaining element and removing that
element from all its cells. Mizrahi, Bar-Lev, Yaakobi, and
Rottenstreich~\cite[Section~3.1.2 of the preprint]{MBYR} consider
maps that guarantee recovery of every set up to a specified size.
Here a graph has to work only for the intersections assigned to it.
This permits a deterministic construction with two locations per
element. We must also retrieve the cell contents for a specified
intersection from storage shared with other queries.

The query bound uses the signed-integer clause of Theorem~5.1
of Uzna\'nski's unrefereed preprint~\cite{Uzn}, stated below as
Theorem~\ref{thm:thin}. Proposition~\ref{prop:reduction} isolates
the reduction to a single product. Its proof, including the
construction time, is independent of that preprint.

Element names and set identifiers are word-sized integers. The input
consists of the $N$ distinct membership pairs $(i,x)$ with $x\in S_i$.
Thus there are at most $N$ nonempty sets, regardless of $m$.
An absent identifier denotes an empty set. Equal sets may have
different identifiers, and a query may specify the same set twice.
We report the original names in arbitrary order. The word size is
$\Theta(\log N)$ bits with a constant large enough for the addresses
and polynomially bounded intermediate integers below. Integer
arithmetic, comparisons, shifts, Boolean operations, random access
and the output of one word take constant time. All logarithms are
binary. For bounded input sizes we may scan the input directly.

\subsection{Formal verification}

We provide a formalization in Lean 4 of the principal mathematical arguments and resource bounds underlying Theorem 1 and Corollary 1. The formalization establishes the existence of a shared-array index, proves that each query reports precisely the common elements without repetition, and verifies the asymptotic bounds on explicit expressions for storage, construction work, and query work. It also establishes that the resulting space–time product improves upon the conjectured bound by more than any fixed polylogarithmic factor.

The formalization incorporates Uznański’s Lean development [10] for exact signed-integer matrix multiplication. In particular, the final results do not assume an unproved matrix multiplication hypothesis. The proofs use only Lean’s standard axioms and contain no admitted statements.

The formalization concerns mathematical algorithms and their associated cost expressions. It includes a finite-word verification of the shared-window subtraction and forest traversal, but does not constitute an instruction-level verification of a complete word-RAM implementation. The correspondence between the cost expressions and the word-RAM operations is justified by the arguments in the paper.

The formal statements, source files, dependency revisions, and reproduction instructions are available in the accompanying repository.

\section{Encoding an intersection}\label{sec:encoding}

\subsection{Which answers need to share storage?}

We seek to save a factor of $R$ over the standard space bound
$N^2/T$. Write $K=TR$, so our budget is $O(N^2/K)$ words.
This determines the side $L$ of the array we can afford:
$L=\Theta(N/\sqrt K)$. We shall use the following values, with
$R$ the largest power of four satisfying $R^{99}\le N$:
\begin{equation}\label{eq:params}
        T=R^{14},\qquad K=R^{15},\qquad L=8R^{183/2}.
\end{equation}
Indeed $R^{99}\le N<(4R)^{99}$, so $T=\Theta(N^{14/99})$
and $L^2=64R^{183}=\Theta(N^2/K)$. Rounding $R$ this way makes
$\sqrt T$, $\sqrt K$ and $L$ powers of two. For now only the
space budget matters; Section~\ref{sec:addresses} explains the exponents.

For each element $x$, let $A_x=\{i:x\in S_i\}$ and let
$f_x=|A_x|$ be its frequency. Keep the $K$ most frequent elements,
breaking ties by name, or all the elements if there are fewer than
$K$. For every other element $x$, append its name to a list for
each ordered pair in $A_x\times A_x$. We call these elements
\emph{rare}. Since each has frequency at most $N/K$, the total
number of entries in the lists is at most
\begin{equation}\label{eq:rare}
                  \sum_{x\ {\rm rare}} f_x^2
             \le \frac{N}{K}\sum_x f_x=\frac{N^2}{K}.
\end{equation}
Only nonempty lists of rare matches appear in the directory of pairs.

Write $S_i^\ast$ for the list of kept elements of $S_i$ and
$\ell_i=|S_i^\ast|$ for its length. Number the kept elements
consecutively and store their original names, the lists and a
membership bit for each kept element in each nonempty input set.
Even allowing one word per bit, this costs $O(NK)$ words, within
our budget since $K^2\le N$ for the parameters we use.

Call a kept list \emph{long} if its length exceeds $T$ and
\emph{short} otherwise. Every query first reports its rare matches.
If either kept list is short, we scan the shorter one against the
membership bits of the other. This leaves only pairs of long lists.
There are at most $(N/T)^2$ such ordered pairs, so we can allot
$O(T/R)$ words to each. We can nevertheless afford to \emph{read}
$T$ words if other pairs use them too.

\subsection{Two cells per element}\label{sec:walk}

Fix a pair $(i,j)$ of long lists and put
$a=|S_i^\ast\cap S_j^\ast|$. We would like to supply the query
with a square of $V=B^2$ cells, where $B$ is the side of the square
and $V$ is of order $T+a$. Number its cells in row order, starting
at zero, so that row $r$ and column $c$ specify cell $rB+c$ for
$0\le r,c<B$. Regard these cells as vertices. A \emph{drawing}
for a collection of pairs assigns one undirected edge to each kept
element that occurs in at least one of their intersections. Each
edge has distinct endpoints, but two edges may have the same
endpoints. For $(i,j)$ only the edges of its $a$ common kept
elements are \emph{active}. Two parallel active edges count as a cycle.

Several pairs will use the same drawing, and each layer will
have its own drawing. We give each edge a label unique across
all drawings. If there are $M$ edges in all, use the labels
$M,\ldots,2M-1$ and
store at each label the original element name and the two local
cell numbers. This is a single table shared by all pairs. An element
may have a different label in a different drawing. If no long lists
exist, no table or square is needed.

The desired square for $(i,j)$ contains, at each cell $u$, the sum
\begin{equation}\label{eq:sums}
            s_u=\sum_{\substack{e\ {\rm active}\\u\in e}}\lambda(e),
\end{equation}
where $e$ denotes an edge and $\lambda(e)$ its label. A cell with
no active edge has sum zero, and one with at least two has sum at
least $2M$. Thus $M\le s_u<2M$ identifies a leaf, and
the value $s_u$ itself gives the address of the edge record. In
particular, we need neither a count at the cell nor the identities
of the summands at a vertex of higher degree.

\begin{lemma}\label{lem:walk}
If the active edges form a forest, the query can report the $a$
common kept elements from~\eqref{eq:sums} in $O(V+a)$ time, using
constant workspace beyond the sums and the output.
\end{lemma}
\begin{proof}
Scan the cells in increasing order, starting a walk at each one.
Whenever the current cell $u$ has sum in $[M,2M)$, look up the
label $s_u$, report the element, and let $v$ be the other endpoint.
Subtract the label from both cells and continue at $v$. Otherwise
resume the scan just after the starting point of the walk.

Each subtraction restores~\eqref{eq:sums} for the edges not yet
reported. Only $v$ can become a leaf at this deletion, and we visit
it immediately, even if the scan has passed it. A surviving leaf
would therefore have been processed at its scan position or just
after its last change. Since a forest with any edges has a leaf,
no edge remains. There are $V$ starts and $a$ deletions, and each
deletion reports a different element.
\end{proof}

\begin{table}[b!]
\centering
\caption{Memberships and edge records for two drawings. An entry
$(\lambda;u,v)$ means that the element adds the label $\lambda$
at both cells $u$ and $v$ when it is common to the two lists.}
\label{tab:example}
\smallskip
\renewcommand{\arraystretch}{1.14}
\begin{tabular}{@{}cccc@{}}
\toprule
Element & Lists containing it & Drawing 1 & Drawing 2\\
\midrule
$x_1$ & $0,1,2$ & $(10;1,0)$ & $(15;3,4)$\\
$x_2$ & $0,1,2$ & $(11;0,2)$ & $(16;1,5)$\\
$x_3$ & $0,1,3$ & $(12;2,3)$ & $(17;6,7)$\\
$x_4$ & $0,2,3$ & $(13;1,2)$ & $(18;1,4)$\\
$x_5$ & $2,3$   & $(14;4,5)$ & $(19;8,9)$\\
\bottomrule
\end{tabular}
\end{table}

\subsection{A running example}\label{sec:example}

Consider four lists, numbered 0 through 3 for this example, and
five kept elements $x_1,\ldots,x_5$. Table~\ref{tab:example} gives
their occurrences and two drawings on squares of side four. Here
$M=10$. We use small squares and prescribed drawings to illustrate
the query, independently of the constants used to prove the bounds.

Lists 0 and 1 share $x_1,x_2,x_3$. On the first drawing these
edges form a path. The scan passes over cell 0, whose sum is
$10+11=21$. At cell 1 it finds the single label 10, reports $x_1$
and subtracts 10 from cells 1 and 0. This leaves 11 at cell 0,
so we return there, as Figure~\ref{fig:forest} shows.

Lists 0 and 2 instead share $x_1,x_2,x_4$. Their edges form
a triangle on the first drawing, with no leaf at which to start.
On the second drawing they form a path. Thus it matters which
drawing we read, even when the two answers have the same size.

\section{Sharing an array of answers}\label{sec:sharing}

We next explain how a query obtains the sums in~\eqref{eq:sums}.
Suppose for now that each pair has been assigned a drawing on which
its active graph is a forest. Section~\ref{sec:draw} will construct
such an assignment. We require a square array $A$ of side $L$,
where $L$ is a power of two of order $N/\sqrt K$. Each local side
$B$ is a power of two at most $L$.
\begin{figure}[t!]
\centering
\forestfigure
\caption{Recovery for lists 0 and 1 on the first drawing of
Table~\ref{tab:example}. Vertices are cell numbers. Solid edges
carry the three active labels; dashed edges are inactive. The bold
sums give the successive lookups along the walk $1,0,2,3$. Cells
6 through 15 are isolated.}
\label{fig:forest}
\end{figure}
\subsection{Writing a rectangle}\label{sec:rectangle}

A layer consists of a drawing and two groups of $L/B$ lists each,
one for the rows and one for the columns. Pad shorter groups with
distinct empty slots. We assign a pair to a layer only if its
first list belongs to the row group, its second to the column
group, and its common kept elements all have edges forming a
forest there. Give each list in the first group $B$ distinct rows
and each list in the second group $B$ distinct columns. The rows
partition the row addresses, and likewise for the columns. Number
the layers $1,\ldots,H$. For layer $s$, write $\rho_s(i,r)$ for
the physical row assigned to local row $r$ of list $i$, and
$\kappa_s(j,c)$ for the physical column assigned to local column
$c$ of list $j$, where $0\le r,c<B$. The two maps are bijections
onto $\{0,\ldots,L-1\}$. The rows or columns of an individual list
need not be consecutive.

Initialize $A$ to zero. Consider the edge of element $x$ in layer
$s$, with label $\lambda$. For its endpoint at cell $rB+c$, add
$\lambda$ to every entry of the rectangle
\begin{equation}\label{eq:rectangle}
 \{\rho_s(i,r):x\in S_i^\ast\}\ \times\,
 \{\kappa_s(j,c):x\in S_j^\ast\},
\end{equation}
where $i$ and $j$ range over the first and second groups of the
layer. Make the same addition at the other endpoint, using its
local coordinates. The two rectangles are disjoint: the endpoints differ in at least one coordinate, and the address map on that axis is a bijection. Repeat for all edges in all layers, adding to the same array throughout.

For an edge present in a layer, the two membership tests
in~\eqref{eq:rectangle} do not depend on the assignment of the
pair. We include even those crossings whose answers are read
elsewhere. Omitting them could destroy the Cartesian product
that lets us describe the addition by two vectors.

\subsection{Reading a window}\label{sec:window}

For a pair $(i,j)$ assigned to layer $s$, let $I$ and $J$ be
the two vectors of physical addresses
\[
 I=(\rho_s(i,r))_{0\le r<B},\qquad
 J=(\kappa_s(j,c))_{0\le c<B}.
\]
Store these vectors once per list on its axis in the layer.
The pair needs only two pointers to them. Write $A[I,J]$ for
the \emph{window} whose $(r,c)$ entry is
$A[I_r,J_c]$. The contribution from layer $s$ to this window
is exactly~\eqref{eq:sums}, since every matching element has
made its two additions and the two address maps are bijections.

Consider a rectangle $U\times W$ of another layer, with label
$\lambda$, where $U$ and $W$ are the sets of physical rows and
columns in~\eqref{eq:rectangle}. Its contribution to this window
is the outer product $f g^{\mathsf T}$ of the column vectors
\[
          f_r=\lambda\,\ind[I_r\in U],\qquad
          g_c=\ind[J_c\in W].
\]
Here $\ind[E]$ is one if condition $E$ holds and zero otherwise.
For every nonzero restriction, append $f$ to the columns of $F$
and $g^{\mathsf T}$ to the rows of $G$. If there are $h$ such
restrictions, we have stored a $B\times h$ matrix and an
$h\times B$ matrix for the pair.

\begin{lemma}\label{lem:identity}
The square of sums for the assigned pair is
\begin{equation}\label{eq:window}
                            A[I,J]-FG ,
\end{equation}
where the product is zero if $h=0$.
\end{lemma}
\begin{proof}
The product sums all the restricted rectangles of the other
layers, with their multiplicities even when several cover the
same entry. Subtracting it leaves precisely the contribution of
the assigned layer.
\end{proof}

\begin{figure}[t!]
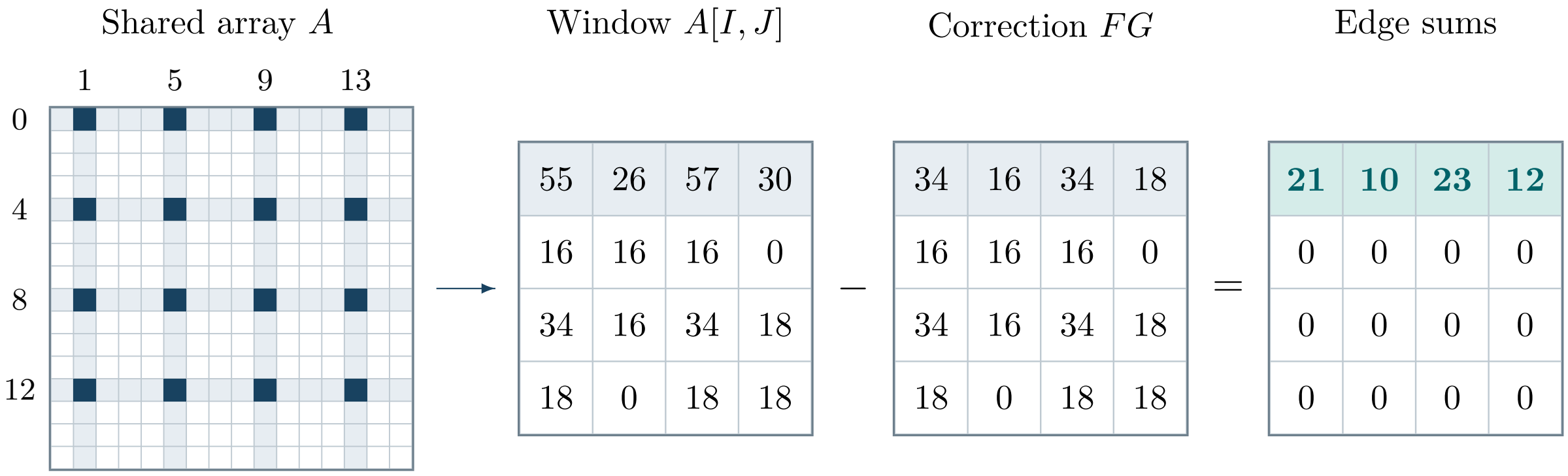

\centering
\windowfigure
\caption{The sixteen marked entries of the shared array form the
window for lists 0 and 1. On the left, shading marks the selected
rows and columns. In the three matrices it marks the first local
row. Each window entry includes cell 1 of a different square on
layer 2. Subtracting the two outer products in~\eqref{eq:factors}
recovers the sums in Figure~\ref{fig:forest}.}
\label{fig:window}
\end{figure}

To see why the inner dimension $h$ can be small, return to
Table~\ref{tab:example}. Take $L=16$ and use the two drawings
as layers with all four lists on both axes. Assign $(0,1)$ to
the first layer. In the two layers we choose
opposite orders for the list number and the local coordinate:
\[
\begin{array}{ll}
 \rho_1(i,r)=4r+i, & \kappa_1(j,c)=4c+j,\\
 \rho_2(i,r)=4i+r, & \kappa_2(j,c)=4j+c .
\end{array}
\]
Thus $I=(0,4,8,12)$ and $J=(1,5,9,13)$. All sixteen entries
in the window refer to local cell 1 on layer 2, although the
list numbers on that layer range from 0 to 3 on each axis.
Only $x_2$ and $x_4$ use this cell. Their labels and memberships
give
\begin{equation}\label{eq:factors}
 F=\begin{pmatrix}16&18\\16&0\\16&18\\0&18\end{pmatrix},
 \qquad G=\begin{pmatrix}1&1&1&0\\1&0&1&1\end{pmatrix}.
\end{equation}
Why does $x_4$ contribute when list 1 does not contain it?
Physical address $(0,1)$ refers to the pair $(0,0)$ on layer 2.
List 0 contains both elements, so the first sum in
Figure~\ref{fig:window} is $55-16-18=21$.

\subsection{How small must the correction be?}

The two factors in the example have as many entries between them
as the window. We need much shorter descriptions. More precisely,
we will prove the following reduction without making any assumption
about the time for matrix multiplication.
\pagebreak
\begin{proposition}[Reduction]\label{prop:reduction}
With the parameters of~\eqref{eq:params}, a deterministic index
can be constructed in $O(N^2)$ time using $O(N^2/K)$ words, including
workspace. Each query requires $O(T+p)$ work and at most one exact
integer product of dimensions $B\times h$ and $h\times B$, where
\[
 B^2=O(T+p),\qquad 1\le h\le B^\beta
 \quad\text{for a fixed }0<\beta<1/2 .
\]
When a product is needed, $B\ge\sqrt T$ and all input entries
belong to $[0,B^3]$. The work and space bounds exclude the cost
of the multiplication itself.
\end{proposition}

Why insist on a fixed gap below $1/2$? We must evaluate the product
in the time it takes to read the window. Even a logarithmic factor
on $B^2$ could multiply the cost of reporting a large answer.
The gap lets us use the following result.

\begin{theorem}[Uzna\'nski~{\cite[Theorem~5.1 and Appendix~H]{Uzn}}]\label{thm:thin}
Fix $0<\beta<1/2$ and $C>0$. For $1\le h\le B^\beta$ the exact
product of a $B\times h$ matrix and an $h\times B$ matrix of signed
integers of magnitude at most $B^C$ can be computed in deterministic
$O(B^2)$ time on a word RAM with $\Theta(\log B)$-bit words, including
preprocessing.
\end{theorem}

This is the signed-integer clause with both outside exponents
equal to one. The implementation also uses $O(B^2)$ words of
workspace, as we verify in Appendix~\ref{app:build}.

To bound $h$ for \emph{every} pair, recall how
the two columns of $F$ arose in~\eqref{eq:factors}: the window
saw one cell of the other layer, and that cell had two incident
edges. Section~\ref{sec:draw} bounds the number of edges per
cell and the number of layers. Section~\ref{sec:addresses}
bounds the number of cells visible in those layers.

\section{Choosing the layers}\label{sec:draw}

\subsection{Grouping pairs by the size of the answer}

For each ordered pair $(i,j)$ of long lists, compute
$a=|S_i^\ast\cap S_j^\ast|$ during construction. Take $V=B^2$
to be the least power of four at least $\max\{T,64a\}$. Then
\begin{equation}\label{eq:area}
       T\le V\le64K,\qquad a\le V/64,\qquad V=O(T+a).
\end{equation}
The lower bound $T$ gives even an empty answer room to spread
out the possible contributors to its cells. The factor 64 leaves
room to choose edges for many pairs at once.

Large windows can be needed only by pairs of sufficiently long
lists. To keep these pairs in as few layers as possible, order
the long lists by nonincreasing kept length. At side $B$ cut
this order into consecutive groups of $L/B$ lists, padding the
last group if needed. For each ordered pair of groups, collect
the pairs of lists at their crossings that require side $B$.
Each nonempty collection is a \emph{batch}. A drawing for a batch
fits in a layer. We will assign at least half the pairs to one
layer and repeat on the unassigned pairs of the batch.

For each drawing we choose one edge for each kept element common
to at least one pair still waiting. At most $K$ edges are needed.
We impose the degree bound
\begin{equation}\label{eq:degree}
                         D_V=\ceil{8K/V}
\end{equation}
on the entire drawing, not just on the active edges of a pair.
This is within a constant factor of the average degree if all
$K$ elements are needed.

\subsection{Covering half a batch}\label{sec:cover}

To see how to keep a drawing useful to many pairs, consider
inserting one more active edge into a forest. An edge within a
component closes a cycle. An edge between two components is
harmless for now, but it increases the number of choices that
would close a cycle later. Joining components of sizes $x$ and $y$
connects exactly $xy$ previously disconnected unordered pairs of
vertices. We charge the insertion for these new connections.

\begin{lemma}\label{lem:half}
For any nonempty collection of waiting pairs in a batch, a
deterministic choice of edges satisfying~\eqref{eq:degree} makes
the active graph a forest for at least half the pairs.
\end{lemma}
\begin{proof}
If every intersection in the batch is empty, the empty drawing
works for all pairs. Otherwise $V\ge64$ by~\eqref{eq:area}.
Start with a graph of $V$ isolated vertices and a charge of zero
for each waiting pair. We follow that pair until its accumulated
charge reaches or exceeds $V$, at which point we defer it to a
later drawing. A cell is available as an endpoint if its current
degree in the entire drawing is less than $D_V$. Since the sum of
degrees is at most $2K$, at least $3V/4$ cells are available.

Process the needed elements in a fixed order. For the current
element consider just the pairs that contain it in both lists
and have not been deferred. Call these pairs participants in
this step. We choose the same two endpoints for all of them.
\begin{enumerate}
\item At each available vertex sum the sizes of its components
      over the participating graphs. Choose a vertex $u$ of
      minimum sum.
\item For each available vertex $v\ne u$, compute the charge in
      each participating graph. It is $V$ if $u$ and $v$ are
      already connected, and otherwise the product of the sizes
      of their two components. Choose $v$ minimizing the sum of
      the charges.
\end{enumerate}
Break ties by cell number. Insert the edge $uv$ in the drawing,
add the charges, and join the components in each graph that we
continue to follow. This also covers a step with no participants,
when both sums are zero. A pair that closes a cycle is deferred,
as is a pair that reaches the threshold without closing a cycle.

In a graph still being followed, let $c$ denote the accumulated
charge and $b_1,\ldots,b_k$ the sizes of its $k$ components,
including isolated vertices. We have
\[
       c=\sum_{r=1}^k\binom{b_r}{2},\qquad
       \sum_{r=1}^k b_r^2=V+2c<3V.
\]
Each component of size $b_r$ contributes $b_r$ to the size at
each of its $b_r$ vertices. The mean size over available vertices
is therefore at most $3V/(3V/4)=4$. If there are $q$ participants,
the sum at the chosen first vertex is at most $4q$.

Fix this vertex and consider a participating graph in which its
component has size $x$. Summing the possible charges for the
second vertex gives at most
\[
                      xV+x\sum_{r=1}^k b_r^2\le4xV .
\]
The first term pays for the vertices in the same component.
There are at least $3V/4-1\ge2V/3$ choices for the second
vertex. Its mean charge is thus at most $6x$. Summing over
the participants, the minimum total charge is at most $24q$.

Each waiting pair participates at most $V/64$ times by
\eqref{eq:area}. The mean accumulated charge over the original
waiting pairs, including those deferred, is at most $24V/64$.
Fewer than half can have spent $V$. All remaining pairs have
forests, as required.
\end{proof}

We finish each drawing before proceeding to the deferred pairs.
The new drawing uses fresh cells in its own layer, with all
charges reset. Although a pair can be considered in several
drawings, it is assigned to exactly one of them. The query need
never test whether a walk will succeed.

\begin{lemma}\label{lem:layers}
The total number of layers is $H=O(R\log N)$.
\end{lemma}
\begin{proof}
Both lists of a pair requiring area $V$ have length greater than
$V/256$. This follows from the definition of a long list if
$V=T$; otherwise $V<256a$ by rounding. These lists thus belong
to a prefix of length at most $256N/V$. Since a group contains
$L/B$ slots, the number of batches at this size is at most
\[
           \left\lceil\frac{256N}{BL}\right\rceil^2
                  =O(K/V),
\]
where $L=\Theta(N/\sqrt K)$ and $V\le64K$ absorb the rounding.
Lemma~\ref{lem:half} gives $O(\log N)$ layers per batch. Summing
$K/V$ over successive powers of four starting at $T$ gives
$O(K/T)=O(R)$.
\end{proof}

\section{Choosing the addresses}\label{sec:addresses}

We can still permute the rows and columns of each layer. In
Section~\ref{sec:window} two layers used disjoint positions for
their local coordinate bits. We cannot in general do this for
all layers, but we can bound the cost of the positions they share.

\begin{figure}[t!]
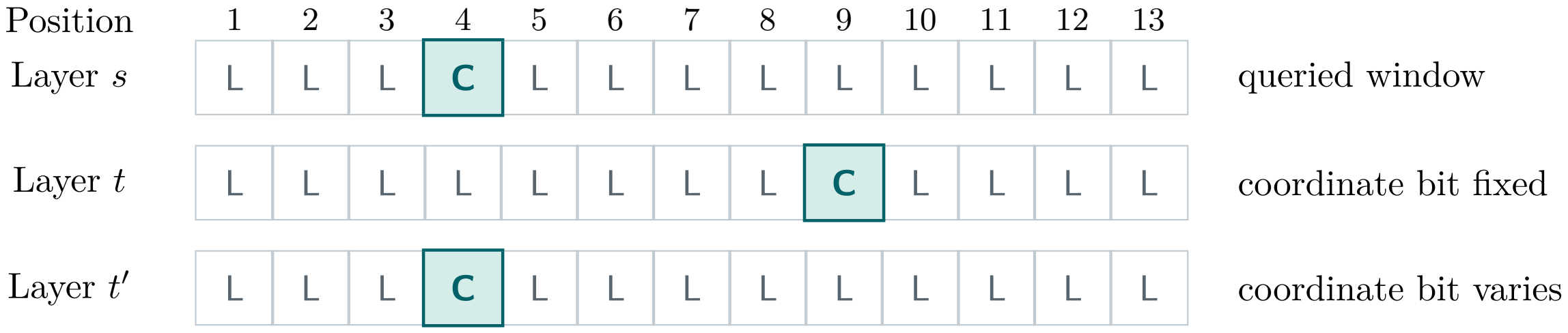

\centering
\addressfigure
\caption{One row address block in three layers. In a window of
layer $s$ only bit 4 varies. Layer $t$ reads it as a list bit
(\textsf{L}), so the query visits different lists at the same
local row. Layer $t'$ reads it as a coordinate bit (\textsf{C}),
doubling the number of visible local rows.}
\label{fig:bits}
\end{figure}

\subsection{List bits and coordinate bits}

Let $d=\log\sqrt T=7\log R$ be the number of bits of a local
coordinate at the smallest size. Each of the two axes needs at
most $\log(8\sqrt K)=d+\log\sqrt R+3$ coordinate bits.
By~\eqref{eq:params}, we have
\begin{equation}\label{eq:bits}
      \log L=13d+\log\sqrt R+3
\end{equation}
address bits. Divide the first $13d$ positions into $d$ blocks of
13 positions each. In each block choose one position for a bit
of the local coordinate. For a layer of side $B$, use also the
first $\log(B/\sqrt T)$ positions after the blocks for the
remaining coordinate bits. There are enough by~\eqref{eq:area}.
Put the bits of the list's slot number, between 0 and $L/B-1$,
in all other positions. Within each field use increasing order
of bit positions. Reading the two fields separately inverts the
map, proving the required bijection on each axis.

The choices in the blocks specify a string of $2d$ letters from
$\{1,\ldots,13\}$ per layer, the row choices followed by the
column choices. For distinct layers $s,t$, let $h_{st}$ be the
number of positions in which their strings agree. Figure~\ref{fig:bits} illustrates why an agreement matters.

\begin{lemma}\label{lem:width}
For any window assigned to layer $s$, the number $h$ of columns
of $F$ satisfies
\[
                        h=O\left(R\sum_{t\ne s}2^{h_{st}}\right).
\]
\end{lemma}
\begin{proof}
In the window the list bits of layer $s$ are fixed. A change
in an address bit can change the local cell of layer $t$ only if
both layers use that bit for a coordinate. Within the blocks
there are $h_{st}$ such
bits on the two axes together. Outside the blocks we may count
all the coordinate bits of $t$, whether or not they vary. If its
area is $V_t$, these bits have $V_t/T$ possible settings.

The window therefore sees at most $2^{h_{st}}V_t/T$ distinct
cells of $t$. At each cell there are at most
$D_{V_t}=O(K/V_t)$ incident edges by~\eqref{eq:degree} and
$V_t\le64K$. Each end contributes at most one column, regardless
of how many different list pairs use that cell. Multiplying the
two bounds cancels $V_t$ and leaves $O(2^{h_{st}}K/T)$ columns
from layer $t$. Sum over $t\ne s$.
\end{proof}

The cancellation is why we can put squares of all sizes in the
same array. A layer with larger squares may expose more cells,
but each of its cells has fewer possible contributors.

With $O(R\log N)$ layers, even disjoint positions would give
a bound of $O(R^2\log N)$ columns. The square root of the
smallest side is $R^{7/2}$. We can therefore afford a mean
overlap factor $2^{h_{st}}$ below $R^{3/2}$ by a fixed power
of $R$, separately for every $s$.

\subsection{A bound for every window}

If we regard a layout as the set of its chosen positions in the
blocks, $h_{st}$ is the size of the intersection of two such sets.
The weak designs of Raz, Reingold, and Vadhan~\cite[Definition~6
and Lemma~15 of the authors' version]{RRV} bound the sum of
$2^{h_{st}}$ over \emph{earlier} sets $t$. We use their block
construction, with one additional averaging step because a window
receives contributions from later layers as well.

\begin{lemma}\label{lem:letters}
For $H\ge1$ we can choose the strings deterministically so that
each layer $s$ satisfies
\[
                 \sum_{t\ne s}2^{h_{st}}\le4H(14/13)^{2d}.
\]
\end{lemma}
\begin{proof}
Construct $2H$ candidate strings successively. When starting a
new string give each earlier string weight one. At the next
position partition the earlier strings by their letter there.
Choose a class of least total weight, allowing empty classes,
and use its letter. Double the weights in that class. The thirteen
class totals sum to the current weight, so at most a thirteenth of
it doubles.
After $2d$ steps the weight of an earlier string is two raised
to its number of agreements with the new one.

It follows that the sum of these final weights over all unordered
pairs of candidates is at most $\binom{2H}{2}(14/13)^{2d}$.
For each candidate sum its weights against all the others. The
mean of these sums is at most $(2H-1)(14/13)^{2d}$, since each
pair is counted twice. Keep the $H$ candidates of smallest sum.
Each has sum at most twice the mean, and discarding the other
candidates cannot increase it. Assign one retained string to each
layer.
\end{proof}
\pagebreak
By Lemmas~\ref{lem:layers}--\ref{lem:letters}, every correction has
inner dimension
\begin{equation}\label{eq:thin}
       h=O\bigl(R^2\log N\,(14/13)^{2d}\bigr)
        =O\bigl(R^{2+14\log(14/13)}\log N\bigr).
\end{equation}
The integer inequality $14^{28}<8\cdot13^{28}$ gives
$2+14\log(14/13)<7/2$. Since $B\ge R^7$, we may fix
$\beta$ strictly between $(2+14\log(14/13))/7$ and $1/2$.
The strict inequality absorbs the constant and logarithm
in~\eqref{eq:thin}, giving $h\le B^\beta$ for all sufficiently
large $N$.

This calculation explains the exponents in~\eqref{eq:params}.
With smallest side $R^7$, blocks of 12 bits would give
$(13/12)^{28}>8$, whereas 13 bits suffice. The blocks then
occupy $91\log R$ bits per axis. Allowing for the extra positions
gives $L=8R^{91+1/2}$. To fit the space budget we need
$N$ of order $L\sqrt K$, hence of order $R^{91+1/2+15/2}=R^{99}$.
Appendix~\ref{app:letters} considers other block lengths.

\section{The index and its cost}\label{sec:cost}

\begin{proof}[Proof of Proposition~\ref{prop:reduction}]
For $N$ below a fixed threshold we store the input and answer by
direct comparison, with no multiplication. Take the threshold
large enough for the bounds below and in~\eqref{eq:thin}.

With the parameters in~\eqref{eq:params}, form the lists of
Section~\ref{sec:encoding} and assign the long pairs to layers
as in Section~\ref{sec:draw}. We can now number the edges and
fill the shared table of labels. Choose the addresses by
Section~\ref{sec:addresses}. Each rectangle in~\eqref{eq:rectangle} supplies both an
addition to $A$ and, by restriction, one term for every window
of another layer that it meets.

The complete query for $(i,j)$ is as follows.
\begin{enumerate}
\item Look up the two identifiers by binary search. If either
      is absent, return the empty answer. Otherwise find the list
      of rare matches by binary search and report its contents,
      if any.
\item If either kept list is short, scan the shorter list and
      report the elements whose membership bits in the other list
      are set. This completes the query in this case.
\item Otherwise use the two ranks in the length order to retrieve
      the pair's record in constant time. Follow its pointers to
      $I,J$, copy $A[I,J]$ and subtract $FG$ if $h>0$.
      Apply the walk of Lemma~\ref{lem:walk} to the resulting sums.
\end{enumerate}

Lemma~\ref{lem:identity} supplies exactly the active sums.
By Lemma~\ref{lem:half} the active graph is a forest, so
Lemma~\ref{lem:walk} reports each common kept element once.
These and the rare matches partition the answer. The searches
take $O(\log N)=O(T)$ time. Apart from the product, the last step
takes $O(B^2+a)=O(T+p)$ time by~\eqref{eq:area}, even for $a=0$.
Each query uses its own copy.

There are $M\le HK=O(R^{16}\log N)$ labels. Each contributes at
most once to any array entry, so the entry is at most $2M^2$.
Each factor entry is at most $2M\le B^3$ since $B\ge R^7$.
Equation~\eqref{eq:thin} gives the required bound on $h$.

The shared array and the rare lists occupy $O(N^2/K)$ words,
as do the kept lists, membership bits and label table together.
The shared address vectors use $O(HL)$ words, also within this
bound. Each long pair stores $2Bh$ factor entries and a constant
number of pointers and dimensions. Even at the largest size,
\[
             B^{3/2}=O(K^{3/4})=O(R^{45/4})=o(T/R).
\]
Since $h\le\sqrt B$, the records for at most $(N/T)^2$ pairs
fit in $O(N^2/K)$ words. Appendix~\ref{app:build} proves the
deterministic $O(N^2)$ construction bound and accounts for
temporary storage during construction.
\end{proof}

\begin{proof}[Proof of Theorem~\ref{thm:main}]
Apply Proposition~\ref{prop:reduction}. Whenever a product is needed,
$\sqrt T\le B\le8\sqrt K$, so $\log B=\Theta(\log N)$.
Theorem~\ref{thm:thin} with $C=3$ gives deterministic time
$O(B^2)=O(T+p)$, including setup. The product needs $O(B^2)$
words by Appendix~\ref{app:build}. This fits within the index
bound $O(N^2/K)=O(N^{183/99})$, and $T=\Theta(N^{14/99})$.
\end{proof}

\section{Conclusion}

We have shown that the standard space–time tradeoff for static SetIntersection is not optimal on the word RAM. For every fixed \(0<\tau<1\), our data structure achieves a polynomial reduction in space while retaining worst-case query time \(O(T+p)\) for \(T=\lceil N^\tau\rceil\). In particular, at \(\tau=14/99\), we obtain \(ST=O(N^{2-1/99})\), refuting the Strong SetIntersection Conjecture. Together with the lower bound of Afshani and Nielsen, this establishes a polynomial separation between the word RAM and the pointer machine for intersection reporting.

The principal contribution is a method for sharing storage among many intersections without incurring a corresponding increase in query time. The construction exploits the Cartesian product structure of the contributions made by individual elements. By choosing the addresses at which these contributions are stored, we ensure that the information needed to isolate any particular intersection admits a compact representation that can be evaluated efficiently. Encoding the common elements as edges of a forest then permits their recovery in time linear in the size of the resulting array.

The optimal space–time tradeoff for SetIntersection remains open. Our analysis bounds the size of each correction by counting the contributing rectangles individually, without exploiting dependencies among them. A more economical representation of these contributions may lead to larger polynomial savings. Reducing the preprocessing time while preserving the space and query guarantees is another natural direction for future work.

\section*{Acknowledgments}
Generative AI contributions come from Astra 6.3 (OpenAI), in collaboration with Gemini 4 Carbon (Google). We thank the Google Antigravity team for their model usage grant via the Google Antigravity for science program.

\pdfbookmark[1]{References}{paperrefs}

\clearpage
\appendix
\section{Construction time and workspace}\label{app:build}

The main space constraint during construction concerns the active
graphs. Expanding all the intersections at once could use as much
space as the standard index. Within a single batch, however, we
can afford a separate graph for every waiting pair. The reason is
the same one that allows the layer to fit in the shared array:
there are at most $(L/B)^2$ pairs, each with $B^2$ cells.

\paragraph{Directories and batches.}
Sort the membership pairs by element to obtain the frequencies
and the sets $A_x$ of Section~\ref{sec:encoding}. Sort the elements
by frequency. For each rare element $x$, generate the records
$(i,j,x)$ with $i,j\in A_x$. Sort these records by $(i,j)$ and
keep the boundaries of the nonempty lists. Number the nonempty
sets and kept elements consecutively, retaining a sorted directory
of set identifiers and the original element names. By~\eqref{eq:rare},
comparison sorting takes $O((N+N^2/K)\log N)$ time and
$O(N+N^2/K)$ words. Initializing the membership arrays takes
$O(NK)$ time. Both time bounds are $O(N^2)$.

Let $Q$ be the number of ordered pairs of long lists. For each
pair scan one kept list against the other's bits to obtain the
number $a$ of matches. Round $\max\{T,64a\}$ up to a power of
four to obtain $B^2$. Divide the two zero-based ranks in the
length order by $L/B$,
rounding down, to obtain the group numbers. Sort the $Q$ records
on these three keys to obtain the batches. We have used
$O(Q(K+\log N))$ time and $O(Q)$ additional words, without
retaining the intersections.

\paragraph{One drawing.}
Suppose $q$ pairs are waiting at the start of a drawing of area
$V$. Compute their intersections again, this time appending each
pair to a list for each of its common kept elements. These lists
take $O(K+qV)$ words by~\eqref{eq:area}, and $O(qK)$ time to
prepare. For each pair maintain its charge, an indication of
whether it has been deferred, and an array of $V$ pointers.
The pointer at a vertex gives its component's size and list of
members. On joining two components, form the new list and redirect
the pointers of its members. Release the old lists. The arrays
and member lists together use $O(qV)=O(L^2)$ words.

For one element, scan the pairs on its list, ignoring deferred
pairs. Sum the component sizes into an array indexed by the first
endpoint. Once the first endpoint has been chosen, scan the same
list to sum the charges for each possible second endpoint.
Testing whether the two pointers agree takes constant time.
The scans and the updates take $O(V)$ time per listed pair.
An additional $O(V)$ per element suffices to clear the arrays
and choose minima among available vertices. Thus one drawing takes
\[
                      O\bigl(q(K+V^2)+KV\bigr)
\]
time, since there are at most $qV/64$ appearances of pairs on the
lists. We keep the edges and the list of assigned pairs, but discard
the component data before the next drawing.

\paragraph{Summing the costs.}
In each batch the sum of the successive values of $q$ is at most
twice the initial number of pairs by Lemma~\ref{lem:half}. Write
$V_{ij}$ for the area of pair $(i,j)$ and let $\mathcal Q$ be the
set of long pairs. The proof of Lemma~\ref{lem:layers} gives
$V_{ij}<256\min\{\ell_i,\ell_j\}$. In particular,
\[
 \sum_{(i,j)\in\mathcal Q} V_{ij}^2
    \le 256^2\sum_{(i,j)\in\mathcal Q}\ell_i\ell_j
    \le 256^2 N^2.
\]
The total time for the drawings is therefore
$O(QK+N^2+HK^2)=O(N^2)$, since $Q\le(N/T)^2$,
$H=O(R\log N)$ and $V\le64K$.

\paragraph{Addresses.}
Computing the strings in Lemma~\ref{lem:letters} takes
$O(H^2\log N)$ time. For each new letter we scan the earlier
strings to total their weights by letter, then double the weights
in the chosen class. At the end of a string, add the final weight
of each pair to the totals of both candidates. This requires only
$O(H)$ words beyond the strings, since a weight is at most
$2^{2d}=T$ and a total at most $2HT$. Break all ties by
the order of the letters or candidates. Generating the address
maps explicitly, one bit at a time, costs $O(HL\log N)$ time.
The maps, drawings and assignments use $O(Q+H(K+L))=O(N^2/K)$
words. The maps are stored as vectors of $B$ addresses per list.
In the table indexed by the two list ranks, store pointers to
the appropriate vectors of the assigned layer.

\paragraph{Writing the array and the factors.}
Initialize the shared array once. For each of at most $2HK$ ends,
mark its rows and columns in two temporary Boolean arrays of length
$L$ and list the marked addresses. Taking their Cartesian product
visits at most $(N/T)^2$ entries, since there are at most $N/T$
long lists on either axis. For each pair assigned to a different
layer, scan its two address vectors against the Boolean arrays.
If both restrictions are nonempty, append the corresponding column
and row to its record. We may count the terms first and fill
consecutive storage in a second pass, adding to the shared array
only once. Since $B\le8\sqrt K$, the time for this step is
\[
      O\left(L^2+HK\left(L+(N/T)^2\sqrt K\right)\right)
                = O(N^2).
\]
Indeed $HLK=O(NR\sqrt K\log N)$ and
$HK^{3/2}/T^2=O(R^{-9/2}\log N)$ by~\eqref{eq:params}.
The address marks and one pair of temporary vectors use $O(L)$
words in addition to the space already charged for the index.
None of these construction bounds invokes Theorem~\ref{thm:thin}.

\paragraph{Workspace for a query.}
The proof of the signed-integer clause of~\cite[Theorem~5.1]{Uzn}
works modulo a power of two large enough to recover the exact
entries by centered residues. With the notation of
Theorem~\ref{thm:thin}, each dot product has magnitude at most
$hB^{2C}$, so a modulus exceeding twice this bound needs only
$O(\log B)$ bits if chosen as the next power of two.

For clarity, the space bound follows from the implementation
in~\cite[Appendix~H, pp.~39--40]{Uzn}. With outside dimensions
$B,B$, generating the small circuit costs $O((B^2)^{1/2})$ bit
operations. The lookup tables for its gates occupy
$O((B^2)^{1/8}\operatorname{polylog} B)$ words. The algorithm
executes a tensor power of the circuit, applying the same gate
list to successive slices of an array. For fixed $1/2-\beta>0$
the number of stages is constant, with $O(B^2)$ gate applications
in all and a constant number of words per value. Consecutive
storage by stage, slice and gate therefore suffices in $O(B^2)$
words. The private copy and the walk fit in the same order of
space. Even retaining the $p$ output words would fit in the
asserted space bound.

\section{The full range of search overheads}\label{app:range}

The two branches in Figure~\ref{fig:tradeoff} meet at the overhead
of Theorem~\ref{thm:main}. For a smaller overhead we allow more
lists per layer. For a larger one we can afford to query several
smaller indexes. Partitioning by element lets us concatenate
their reports without duplicates.

\begin{corollary}\label{cor:range}
For each fixed $0<\tau<1$ and supplied $T=\ceil{N^\tau}$, the
index takes deterministic $O(N^2)$ time to construct, reports an
intersection in worst-case time $O(T+p)$ and uses $O(N^{2-\varepsilon}/T)$
words including workspace, where
\[
           \varepsilon=\min\left\{\frac{\tau}{14},
                                  \frac{1-\tau}{85}\right\}.
\]
\end{corollary}

\begin{proof}
Take the largest power of four $R$ with
$R^{14}\le T$ and $R^{85}\le N/T$. Thus $R=\Theta(N^\varepsilon)$.
Let $U=R^{14}$ be the overhead per index and
$D=\ceil{NU/T}$ its membership budget, so $R^{99}\le D\le N$.
When $\tau\le14/99$, $U=\Theta(T)$ and we can use $D=N$ instead.

On at most $D$ memberships use the construction of Proposition~\ref{prop:reduction}
with cutoff $U$, $K=UR$ and $L$ rounded up from $8D/\sqrt K$ to a
power of two. Since $L\ge8R^{183/2}$, any extra positions hold list
bits. The proof of Lemma~\ref{lem:layers} uses the total length bound $D$ and
$L=\Theta(D/\sqrt K)$, giving $H=O(R\log D)$. Thus~\eqref{eq:thin}
and the multiplication bound still apply since
$\log R=\Theta(\log D)=\Theta(\log N)$. Using $D$ in place of $N$
and indexing only locally nonempty sets gives $O(D^2/(UR))$ words
and $O(D^2)$ construction time by Appendix~\ref{app:build}.

Sort by element. For each element occurring more than $D$ times,
set aside its sorted list of set identifiers. Pack the rest in order,
starting a new part when the next element's occurrences would not
all fit. Two successive parts together exceed $D$ memberships.
Thus we build $O(N/D)$ indexes and set aside at most $N/D$ lists.

Query every part. For each list set aside, report its element if
binary search finds both identifiers. The answers are disjoint.
Since $D=\Theta(NU/T)$ and $U$ grows polynomially, the overhead is
$O((N/D)(U+\log N))=O(T)$. Space is $O(N+ND/(UR))=O(N^2/(TR))$
since $TR\le N$. Construction takes $O(N\log N+ND)=O(N^2)$ time.
\end{proof}

\section{How much multiplication is needed?}\label{app:letters}

For a polynomial saving it would suffice to have the exact product
of Theorem~\ref{thm:thin} in $O(B^2)$ time and space for \emph{one}
fixed $0<\beta<1/2$, however small. Choose an integer block length
$b$ with $2\log(1+1/b)<\beta$. For any fixed rational $0<\tau<2/(b+1)$,
choose a positive rational $\varepsilon$ so small that
\begin{equation}\label{eq:alternate}
  \frac{(b+1)\tau}{2}+\varepsilon<1,\qquad
  \frac{4\varepsilon}{\tau}+2\log(1+1/b)<\beta,\qquad
  7\varepsilon<\tau .
\end{equation}
This gives $O(N^\tau+p)$ query time, $O(N^{2-\tau-\varepsilon})$
words and deterministic $O(N^2)$ construction.

Round $N^\tau$ and $N^\varepsilon$ down to powers of four $T$ and
$R$, put $K=TR$ and round $N/\sqrt K$ up to a power of two $L$.
The first inequality in~\eqref{eq:alternate} ensures that the
$d=\log\sqrt T$ blocks and extra positions fit:
$bd+\log\sqrt R+3\le\log L$ for large $N$. In Lemma~\ref{lem:letters}
at most a fraction $1/b$ of the weight doubles at a step, so
\[
 h=O\bigl(R^2\log N\,(1+1/b)^{2d}\bigr)
   =O\bigl(N^{2\varepsilon+\tau\log(1+1/b)}\log N\bigr).
\]
Since $B\ge\sqrt T$, the second inequality gives $h\le B^\beta$
for large $N$.

The last inequality ensures that the pair records fit, since
$K^{3/4}/(T/R)=\Theta(N^{(7\varepsilon-\tau)/4})=o(1)$.
It also gives $HK^{3/2}/T^2=O(N^{(5\varepsilon-\tau)/2}\log N)=o(1)$
for preparing the factors and $2HK\le B^3$ for their entries.
Since $b\ge6$, we have $\tau<2/7$ and
$2(\tau+\varepsilon)<32/49<1$, so $K^2=o(N)$. The remaining
estimates in Appendix~\ref{app:build} follow with $H=O(R\log N)$
and $L=\Theta(N/\sqrt K)$.

Theorem~\ref{thm:thin} and Appendix~\ref{app:build} allow every
fixed $0<\beta<1/2$. Since $(7/6)^4<2$, we can take $b=6$ and
obtain a saving for every fixed rational $0<\tau<2/7$ using
just one array, without the partition of Appendix~\ref{app:range}.


\begin{thebibliography}{10}
\small
\setlength{\itemsep}{.3em}
\raggedright
\bibitem{AN}
P.~Afshani and J.~S. Nielsen.
\emph{Data structure lower bounds for document indexing problems}.
\href{https://doi.org/10.4230/LIPIcs.ICALP.2016.93}{ICALP 2016},
93:1--93:15. \href{https://arxiv.org/abs/1604.06264v1}{Full version}.

\bibitem{CP}
H.~Cohen and E.~Porat.
\emph{Fast set intersection and two-patterns matching}.
\href{https://doi.org/10.1016/j.tcs.2010.06.002}{Theoret. Comput. Sci.}
411 (2010), 3795--3800. \href{https://arxiv.org/abs/0909.5146v3}{Preprint}.

\bibitem{GKLP}
I.~Goldstein, T.~Kopelowitz, M.~Lewenstein, and E.~Porat.
\emph{Conditional lower bounds for space/time tradeoffs}.
\href{https://doi.org/10.1007/978-3-319-62127-2_36}{WADS 2017},
421--436. \href{https://arxiv.org/abs/1706.05847v2}{Full version}.

\bibitem{GLP}
I.~Goldstein, M.~Lewenstein, and E.~Porat.
\emph{On the hardness of set disjointness and set intersection with
bounded universe}. \href{https://doi.org/10.4230/LIPIcs.ISAAC.2019.7}{ISAAC 2019},
7:1--7:22. \href{https://arxiv.org/abs/1910.00831v1}{Full version}.

\bibitem{GM}
M.~T. Goodrich and M.~Mitzenmacher.
\emph{Invertible Bloom lookup tables}.
\href{https://doi.org/10.1109/Allerton.2011.6120248}{Allerton 2011},
792--799. \href{https://arxiv.org/abs/1101.2245v1}{Full version}.

\bibitem{KVW}
T.~Kopelowitz and V.~Vassilevska Williams.
\emph{Towards optimal set-disjointness and set-intersection data structures}.
\href{https://doi.org/10.4230/LIPIcs.ICALP.2020.74}{ICALP 2020},
74:1--74:16.

\bibitem{MBYR}
A.~Mizrahi, D.~Bar-Lev, E.~Yaakobi, and O.~Rottenstreich.
\emph{Invertible Bloom lookup tables with listing guarantees}.
\href{https://doi.org/10.1145/3626792}{Proc. ACM Meas. Anal. Comput. Syst.}
7 (2023), 61:1--61:29. \href{https://arxiv.org/abs/2212.13812v1}{Preprint}.

\bibitem{RRV}
R.~Raz, O.~Reingold, and S.~Vadhan.
\emph{Extracting all the randomness and reducing the error in
Trevisan's extractors}.
\href{https://people.seas.harvard.edu/~salil/research/trev-abs.html}{J. Comput. System Sci.}
65 (2002), 97--128.
\href{https://people.seas.harvard.edu/~salil/research/trev.ps}{Authors' version}.

\bibitem{Tomar}
T.~S. Tomar.
\emph{Which fine-grained lower bounds survive the refutation of
3SUM and APSP?} \href{https://doi.org/10.5281/zenodo.25679315}{Preprint,
version 5}, 2026.

\bibitem{Uzn}
P.~Uzna\'nski.
\emph{Thin matrix multiplication in $O(N^2)$ time}.
Preprint, 16 December 2026.
\href{https://raw.githubusercontent.com/izulin/thinmatmul/f0ff8b1c08585df3914ebe0dfd036a4f5131fe49/main.pdf}{Theorem~5.1
(p.~8) and Appendix~H (pp.~39--40)}.
\href{https://github.com/izulin/thinmatmul/tree/f0ff8b1c08585df3914ebe0dfd036a4f5131fe49}{Source
revision \texttt{f0ff8b1c0858}}, 22 December 2026.
\end{thebibliography}
\end{document}